\documentclass[lettersize,journal]{IEEEtran}
\usepackage{tabularx}
\usepackage{amsmath,amsfonts}

\usepackage{algpseudocode}
\usepackage{algorithm}
\usepackage{xcolor}
\usepackage{array}
\usepackage{placeins}

\usepackage[caption=false,font=footnotesize]{subfig}
\usepackage{textcomp}
\usepackage{stfloats}
\usepackage{url}
\usepackage{verbatim}
\usepackage{graphicx}
\usepackage{capt-of}
\usepackage{cite}
\usepackage{amssymb} 
\begin{document}
\title{Quantifying Global Risks of Small-Signal Instability in Grid-Connected DFIG Wind Farms}
\author{Leyou Zhou,~\IEEEmembership{Student Member,~IEEE}, Dan Wu,~\IEEEmembership{Member,~IEEE}, Jianhang Zhu,~\IEEEmembership{Senior Member,~IEEE}, Xiaojie Shi,~\IEEEmembership{Senior Member,~IEEE}, Meng Zhan,~\IEEEmembership{ Member,~IEEE}, Jiabing Hu,~\IEEEmembership{Senior Member,~IEEE}

\thanks{Correspondence: Dan Wu.}

}

\markboth{Journal of \LaTeX\ Class Files,~Vol.~14, No.~8, August~2021}%
{Shell \MakeLowercase{\textit{et al.}}: A Sample Article Using IEEEtran.cls for IEEE Journals}


\maketitle

\begin{abstract}
Evaluating global risks of small-signal instability of grid-connected wind farms is usually difficult due to various interactions among different devices and controllers. Existing methods mainly apply aggregated models to simplify the analysis, which may introduce deviations from the actual farm-level behaviors and conceal certain intra-farm risks. 
This paper proposes a quantitative method for assessing the global risks of small-signal instability of large-scale wind farms with dozens of wind turbines in their granular models. 
Specifically, we develop an optimization framework to solve the shortest paths to the small-signal stability boundary in a high-dimensional control and operation parameter space. The solutions to this formulation quantify stability margins, locate high-risk variational directions, and reveal unstable modes by considering impacts from both the controllers and the working conditions. A structure-aware tensor contraction algorithm is further proposed to substantially improve the computational efficiency of the proposed method, making it feasible to solve wind farms of 100-unit size in around 4 minutes. 
The efficacy of the proposed method is demonstrated on a typical 20-unit wind farm, identifying six different small-signal instability risks that encompass real-eigenvalue instability and oscillatory instabilities ranging from several hertz to hundreds of hertz. 
Their contributors and relevant interactions are further analyzed. Notably, pronounced cross-feeder couplings responsible for oscillations are revealed, which are unforeseen in the aggregated model. 
\end{abstract}


\section{Introduction}
\IEEEPARstart{T}{he} increasing penetration of wind power introduces high  risks of broadband oscillatory instability in power systems \cite{OscillationsCase,huLTP}.
As a common inland wind turbine type, the doubly fed induction generator (DFIG) has been extensively investigated to uncover its underlying  small-signal instability mechanisms and risks\cite{OscillationsCase,SSR_equivalent_circuit,SSR_quantification,SSR_IGE,SSRandHFR1,SSRandHFR2,SCRPLL}.

Early studies revealed different mechanisms of DFIG small-signal instabilities. 
In series-compensated DFIG wind farms, subsynchronous resonance (SSR) was attributed to the negative damping from the induction generator effect \cite{SSR_equivalent_circuit,SSR_quantification,SSR_IGE,Subsynchronous_interactions_in_power_networks_with_multiple_DFIG-based_wind_farms}. 
Subsequently, impedance-based analysis \cite{SSRandHFR1} showed that series- and parallel-compensated weak grids appear capacitive at subsynchronous and high frequencies, respectively, interacting with DFIGs to induce SSR and high-frequency resonance (HFR). 
Beyond DFIG--grid interactions, internal HFR can also occur between the rotor-side converter (RSC) and grid-side converter (GSC) \cite{SSRandHFR2}.

Further studies looked into the risks of control-induced small-signal instability\cite{OscillationsCase}, revealing the critical roles of the phase-locked loop (PLL) \cite{SCRPLL}, inner current loop \cite{PLL_Currentloop_outerloop}, DC voltage loop \cite{PLLandDCVoltage,DCVoltage}, and outer power loop \cite{PLL_Currentloop_outerloop,Innercurrentloops}. 
For instance, PLL parameters affect not only PLL-related low-frequency modes \cite{SCRPLL}, but also medium-frequency resonance between DFIGs and parallel-compensated weak grids \cite{7862270}. 
A high RSC current-loop gain can intensify DFIGs' negative-resistance effect and worsen SSR \cite{SSR_equivalent_circuit}. But reducing its bandwidth can destabilize PLL-related modes \cite{RSC-PLL}.
Similarly, higher active power output aggravates weak-grid PLL instability \cite{SCRPLL}, whereas lower output increases SSR risks in series-compensated systems \cite{SeriesDFIGSSRQuantificationFrequencyScann}.
These studies have identified the key control loops driving oscillatory instability and the associated parameter impacts.

Although effective and fruitful, the above results were mainly obtained from aggregated wind farm models \cite{PLL_Currentloop_outerloop,AdequacyofAggregation,SeriesDFIGSSRQuantificationFrequencyScann,Multi-parameter_bifurcation_analysis,DynamicAggregation,ComparativeAnalysisofsingle-machineeQuivalentMethods,M3ref2,M4ref1}. 
A rigorous dynamic aggregation usually relies on certain restrictive assumptions such as identical unit dynamics and parallel connection to a common bus via separate branches of equal impedance  \cite{DynamicAggregation}.
Unconditionally applying aggregated models may mask intra-farm interactions, distort modal characteristics, and even introduce spurious modes \cite{AdequacyofAggregation,DynamicAggregation,ComparativeAnalysisofsingle-machineeQuivalentMethods}. 
Our prior work demonstrated that the stable parameter domain of an aggregated model can deviate significantly from the domain of a multi-unit granular model \cite{zhoudifferences}. 
Recent studies, in the meantime, have raised a common concern: single-machine stability does not automatically guarantee the overall stability of an actual multi-unit wind farm in which mutual interactions can provoke oscillatory instability~\cite{Multiunit_interaction1,ComparativeAnalysisofsingle-machineeQuivalentMethods}. 
For example, interactions among dynamically similar DFIGs can degrade the damping of DC-link voltage, PLL, and RSC inner current-loop modes while improving that of GSC inner current-loop modes~\cite{Multiunit_similar_Dynamic_interaction}. 
Likewise, interactive instability can also arise among heterogeneous wind turbines with distinct dynamics~\cite{ZHAO2025111144}. 
These interactions are not limited to closely located units. Instead, they may be intensified at a long electrical distance along the same feeder and propagate across different feeders~\cite{Multiunit_across_different_feeders_interaction}.
These intra-farm couplings and interactions substantially complicate the small-signal stability analysis of wind farms, since adjusting a single DFIG's controllers reshapes both its own dynamics and the interactive responses to other units~\cite{Multiunit_across_different_feeders_interaction}. However, existing studies can hardly provide a comprehensive assessment of the global risks of small-signal instability in detailed large-scale wind farms.  
Thus, there is an urgent need to develop advanced methods to address this problem. 

Motivated by this gap, this paper proposes a global instability risk quantification framework that considers detailed multi-unit and controller dynamics for up to 100 wind turbines. 
The main contributions are summarized as follows:
\begin{itemize}
\item A general and scalable framework, applicable to different system sizes and control configurations, is proposed to identify global broadband small-signal instability risks in granular multi-unit wind farms, precisely quantifying stability margins, risk directions, and critical modes.
\item A Structure-Aware Tensor Contraction algorithm is developed by exploiting inherent model sparsity, dramatically accelerating the optimization and solving systems of up to 100 DFIGs in roughly 4 minutes.
\item Quantitative insights into wind-farm instability are established through full parameter analysis, control parameter tuning, and operating condition variations, thoroughly exposing system-level risks to guide robust planning-stage parameter design and secure operational-stage regulation.
\end{itemize}

The rest of this paper is organized as follows.
Section \ref{sec:DFIG Modeling} establishes the dynamic model of the granular wind farm.
In Section \ref{sec:Problem formulation}, the core methodology is formulated with stability-boundary characterization, risk quantification, unified optimization, and sparse-structure analysis.
In Section \ref{sec:Numerical results}, numerical studies are conducted to validate the effectiveness of the proposed framework and evaluate various instability risks in wind farms.
Finally, conclusions are drawn in Section \ref{sec:Conclusions}.

\section{DFIG Modeling}
\label{sec:DFIG Modeling}

This paper considers a general radial wind farm configuration, as shown in Fig.~\ref{fig:System topology}. 
The wind farm consists of $M$ feeders, with $N_m$ DFIGs 
connected to the $m$-th feeder, yielding a total number of 
$N_a=\sum_{m=1}^{M}N_m$ wind turbines. Thus, the feeder 
configuration is denoted by $\eta=[N_1,\ldots,N_M]$.
The DFIGs on feeder $m$ are indexed by
\begin{equation}
    j=s_m,s_m+1,\cdots e_m,s_m=1+\sum_{i=1}^{m-1}N_i,e_m=\sum_{i=1}^{m}N_i
\end{equation}
where $s_m$ and $e_m$ are the respective start and end nodes.

\subsection{Single DFIG Unit Modeling}
The granular model of each DFIG includes the induction generator, RSC and GSC controllers, the filter, and the phase-locked loop (PLL), as explicitly derived in \cite{zhoudifferences}. Let $x_j$, $u_j$, and $k_j$ denote the states, collector-node voltages, and various parameters of the $j$-th DFIG, respectively (Fig.~\ref{fig:DFIG_Control_block}, Table~\ref{tab:state_variables} and Table~\ref{tab:parameters} for detailed variable definitions). The dynamics of the \(j\)-th DFIG can be compactly expressed as
\begin{subequations}
\begin{align}
\dot{x}_j
&=
f_j(x_j,u_j,k_j)
\label{eq:CompactlySingleDFIG_fj}
\\
x_j
&=
[i_{sx,j},i_{sy,j},i_{rx,j},i_{ry,j},\omega_{r,j},
i_{gx,j},i_{gy,j},\notag\\
&\quad
u_{dc,j},u_{sx,j},u_{sy,j},i_{tx,j},i_{ty,j},
\xi_{1,j},\xi_{2,j},\xi_{3,j},\notag\\
&\quad
\xi_{4,j},\xi_{5,j},\xi_{6,j},\xi_{7,j},\xi_{8,j},\delta_j]^{\mathrm T}
\label{eq:CompactlySingleDFIG_xj}
\\
u_j
&=
[u_{x,j},u_{y,j}]^{\mathrm T}
\label{eq:CompactlySingleDFIG_uj}
\\
k_j
&=
[K_{p1,j},K_{i1,j},K_{p2,j},K_{i2,j},
K_{p3,j},K_{i3,j},K_{p4,j},K_{i4,j},\notag\\
&\quad
K_{p5,j},K_{i5,j},K_{p6,j},K_{i6,j},
K_{p7,j},K_{i7,j},K_{p8,j},K_{i8,j},\notag\\
&\quad
\omega_{mref,j},P_{m,j},Q_{sref,j},u_{dcref,j},Q_{gref,j}]^{\mathrm T}
\label{eq:CompactlySingleDFIG_kj}
\end{align}
\label{eq:CompactlySingleDFIG}
\end{subequations}

\begin{table}[h]
\centering
\caption{State Variables $x_j$ of the $j$-th DFIG}
\label{tab:state_variables}
\setlength{\tabcolsep}{3pt}
\begin{tabular}{c l c l}
\hline
Variable & Description & Variable & Description \\
\hline
$i_{sx,j},\,i_{sy,j}$ & Stator current
& $\xi_{1,j}$ & $\mathrm{PI}_1$ integrator state \\
$i_{rx,j},\,i_{ry,j}$ & Rotor current
& $\xi_{2,j}$ & $\mathrm{PI}_2$ integrator state \\
$\omega_{r,j}$ & Rotor speed
& $\xi_{3,j}$ & $\mathrm{PI}_3$ integrator state \\
$i_{gx,j},\,i_{gy,j}$ & GSC current
& $\xi_{4,j}$ & $\mathrm{PI}_4$ integrator state \\
$u_{dc,j}$ & DC-link voltage
& $\xi_{5,j}$ & $\mathrm{PI}_5$ integrator state \\

$u_{sx,j},\,u_{sy,j}$ & DFIG terminal voltage
& $\xi_{6,j}$ & $\mathrm{PI}_6$ integrator state \\
$i_{tx,j},\,i_{ty,j}$ & Transformer current
& $\xi_{7,j}$ & $\mathrm{PI}_7$ integrator state \\
$\delta_j$ & PLL phase angle
& $\xi_{8,j}$ & $\mathrm{PI}_8$ integrator state \\
\hline
\end{tabular}
\end{table}

\begin{table}[h]
\centering
\caption{Parameters $k_j$ of the $j$-th DFIG}
\label{tab:parameters}
\setlength{\tabcolsep}{1pt}
\begin{tabular}{c l c l}
\hline
Parameter & Description & Parameter & Description \\
\hline
$\omega_{mref,j}$ & Rotor-speed reference
& $K_{p3,j},\,K_{i3,j}$ & $\mathrm{PI}_3$ gains \\
$P_{m,j}$ & Active power
& $K_{p4,j},\,K_{i4,j}$ & $\mathrm{PI}_4$ gains \\
$Q_{sref,j}$ & Stator reactive-power reference
& $K_{p5,j},\,K_{i5,j}$ & $\mathrm{PI}_5$ gains \\
$u_{dcref,j}$ & DC-link voltage reference
& $K_{p6,j},\,K_{i6,j}$ & $\mathrm{PI}_6$ gains \\
$Q_{gref,j}$ & GSC reactive-power reference
& $K_{p7,j},\,K_{i7,j}$ & $\mathrm{PI}_7$ gains \\
$K_{p1,j},\,K_{i1,j}$ & $\mathrm{PI}_1$ gains
& $K_{p8,j},\,K_{i8,j}$ & $\mathrm{PI}_8$ gains \\
$K_{p2,j},\,K_{i2,j}$ & $\mathrm{PI}_2$ gains
& & \\
\hline
\end{tabular}
\end{table}

\subsection{Collector-Network Modeling}
\begin{figure}[!tb]
\subfloat[System topology]{%
    \centering    \includegraphics[width=0.55\linewidth]{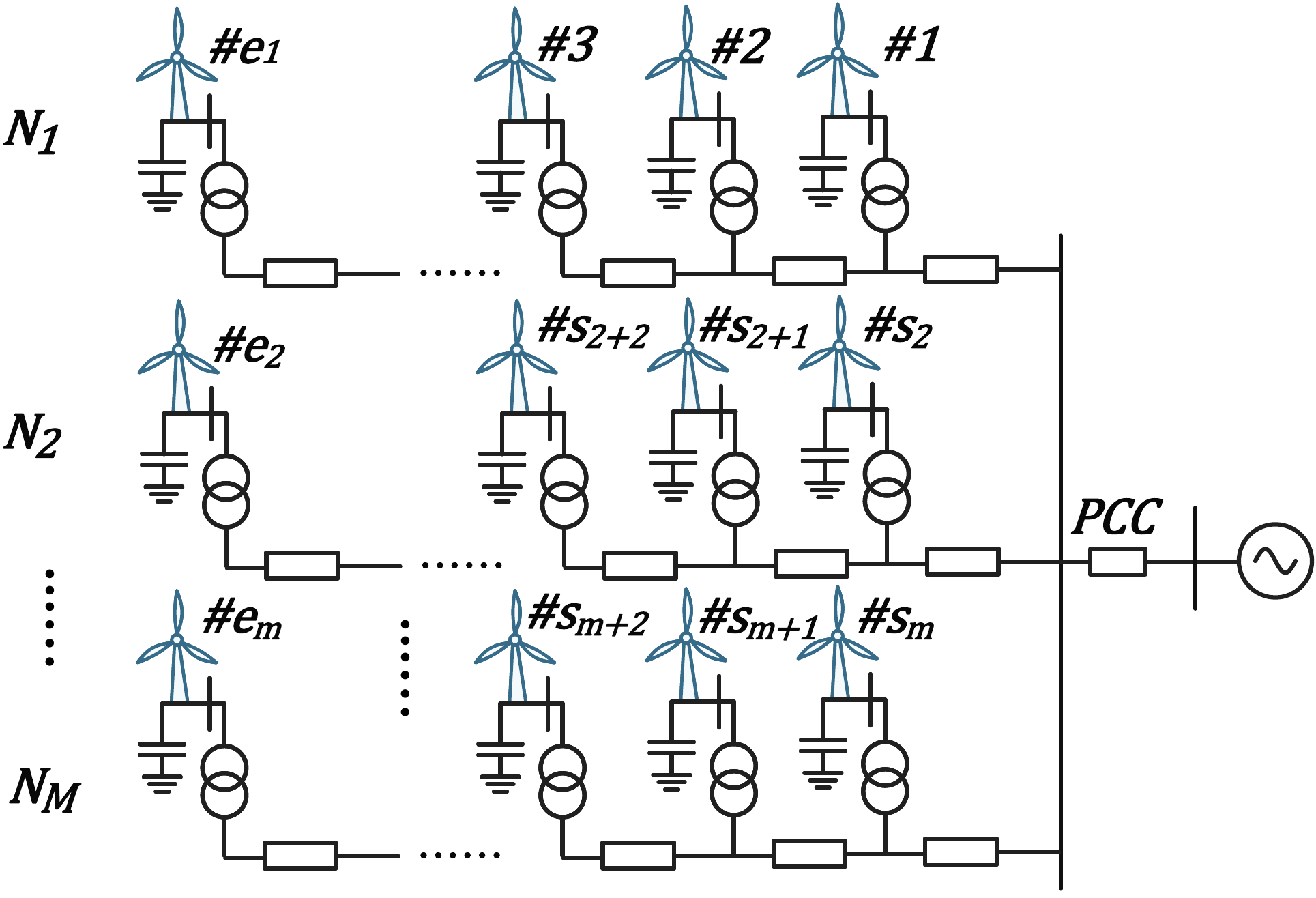}
\label{fig:System topology}
}
\subfloat[The \(j\)-th DFIG collector branch]{%
    \centering    \includegraphics[width=0.45\linewidth]{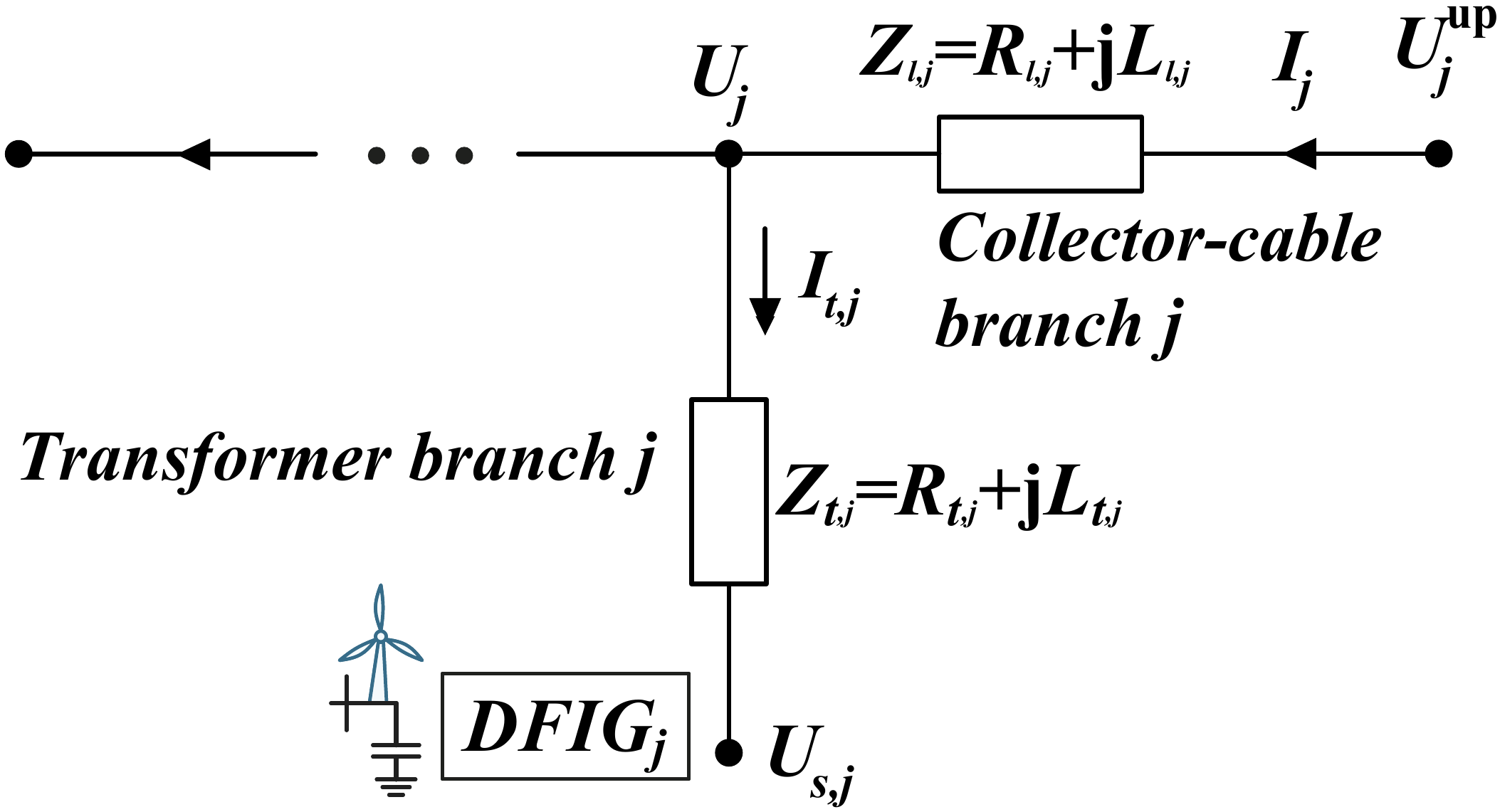}
\label{fig:Collector_Cable_Transformer_DFIG_Branch}
}
\par
\subfloat[Control structure for a single DFIG]{%
    \centering    \includegraphics[width=1\linewidth]{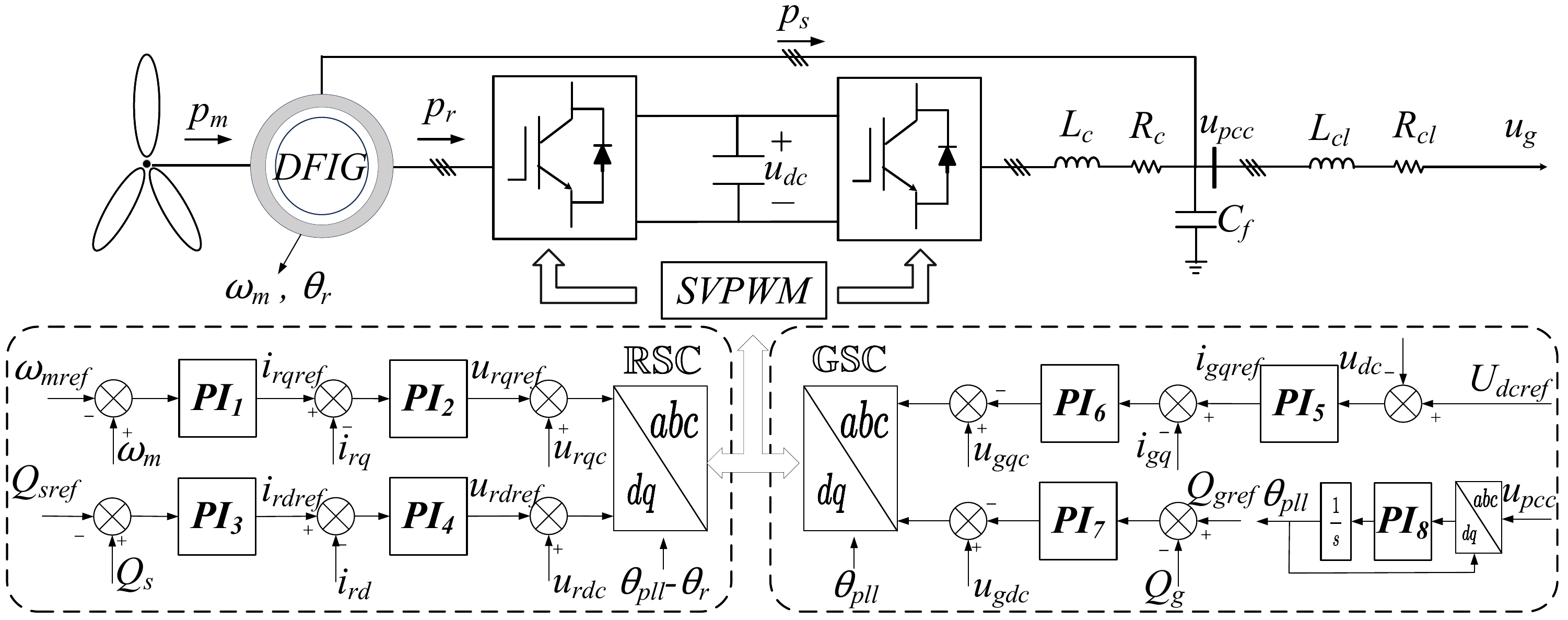}
\label{fig:DFIG_Control_block}
}
\caption{Configuration of the  DFIG wind farm.}
\end{figure}

Using complex notation for the collector network, let $U_{s,0}$ denote the PCC voltage. As omitting line dynamics can  impact the stability assessment \cite{LineDynamicEffects}, all cable dynamics are  considered herein. For the $j$-th DFIG (Fig.~\ref{fig:Collector_Cable_Transformer_DFIG_Branch}), let $U_j$, $U_{s,j}$, $I_j$, and $I_{t,j}$ represent the collector-node voltage, terminal voltage, collector current, and transformer current, respectively. The dynamics of the $j$-th collector cable are given by
\begin{equation}
\label{eq:collector cable branch dynamic}
L_{l,j}\omega_b^{-1}\dot{I}_j
=
U_j^{\mathrm{up}}-U_j-Z_{l,j}I_j,
\end{equation}
where $Z_{l,j}$ is the impedance of the $j$-th cable segment, and $U_j^{\mathrm{up}}$ denotes the upstream voltage:
\begin{equation}
U_j^{\mathrm{up}} = U_{s,0} \; (j=s_m), \quad U_j^{\mathrm{up}} =U_{j-1} \; (j \neq s_m).
\end{equation}
Accordingly, $I_j$ represents the current flowing from this upstream node to node $j$.

Similarly, the dynamics of the transformer branch with impedance $Z_{t,j}$ satisfy
\begin{equation}
\label{eq:transformer branch dynamic}
L_{t,j}\omega_b^{-1}\dot{I}_{t,j} = U_j - U_{s,j} - Z_{t,j}I_{t,j}.
\end{equation}
The  nodal Kirchhoff's current law (KCL) yields
\begin{equation}
\label{eq:KCL constraints}
\dot{I}_j = \chi_j\dot{I}_{j+1} + \dot{I}_{t,j},
\end{equation}
where $\chi_j = 1 \; (j \neq e_m), \quad 0 \; (j = e_m)$.

\subsection{Algebraic Elimination and System ODE Modeling}
Substituting branch dynamics \eqref{eq:collector cable branch dynamic}--\eqref{eq:transformer branch dynamic} into KCL constraints \eqref{eq:KCL constraints}, the internal collector-node voltages can be eliminated, yielding
\begin{equation}
\label{eq:elimination}
\mathbf{U}
=
\mathbf{P}_u^{-1}\mathcal{Z}\mathbf{P}_i\mathbf{I}_t
+
\mathbf{P}_u^{-1}\mathbf{P}_{us}\mathbf{U}_s
\end{equation}%
where $\mathbf{U}$, $\mathbf{I}_t$, and $\mathbf{U}_s$ are the stacked vectors of collector-node voltages, transformer currents, and terminal/PCC voltages, respectively. The matrices $\mathbf{P}_u$, $\mathbf{P}_i$, $\mathbf{P}_{us}$, and $\mathcal{Z}$ are determined solely by the network topology and branch parameters.

Substituting $\mathbf{U}$ from \eqref{eq:elimination} into $u_j$ in \eqref{eq:CompactlySingleDFIG_uj} yields a unified ODE system:
\begin{equation}
    \dot{x}=f(x,k)
    \label{eq:ode}
\end{equation}
For ease of presentation, the system states, parameters, and vector field are arranged as follows:
\begin{equation}
\label{eq:subsystem_representation}
\begin{aligned}
x &= \big[
x_{D,1}^{T},\ldots,x_{D,N_a}^{T},
x_{T,1}^{T},\ldots,x_{T,N_a}^{T},x_L^{T}
\big]^{T}\\
k &= \big[
k_{D,1}^{T},\ldots,k_{D,N_a}^{T},k_L^{T}
\big]^{T}\\
f &= \big[
f_{D,1}^{T}, \ldots, f_{D,N_a}^{T},
f_{T,1}^{T}, \ldots, f_{T,N_a}^{T},
f_L^{T}
\big]^{T}
\end{aligned}
\end{equation}
where $x_{D,j}\in \mathbb{R}^{19}$ and $x_{T,j}\in \mathbb{R}^2$ denote the DFIG and transformer current states at the $j$-th node, respectively; $x_L$ represents the external grid states.
The parameters $k_{D,j}$ and $k_L$ denote the DFIG parameters at the $j$-th node and the external grid parameters, respectively. The terms $f_{D,j}$, $f_{T,j}$, and $f_L$ describe their corresponding dynamics, respectively.

\section{Problem formulation}
\label{sec:Problem formulation}

\subsection{Unified Stability Boundary Formulation}
Consider a nonlinear autonomous system described by ordinary differential equations \eqref{eq:ode}. 
Let \(f:\mathbb{R}^n \times \mathbb{R}^m \to \mathbb{R}^n\) be a  smooth nonlinear mapping, \(x \in \mathbb{R}^n\) be the state vector, and \(k \in \mathbb{R}^m\) be the parameter vector. Assume \(x^*\) is an equilibrium point of \eqref{eq:ode} with the corresponding parameter $k^* \in \mathbb{R}^m$. Denote the Jacobian matrix evaluated at \(x^*\) by $J(x^*,k^*)= D_x f(x^*,k^*)$. 

This paper introduces the real eigen-space
\((u,v,\omega)\), where \(u\in\mathbb{R}^{n}\), \(v\in\mathbb{R}^{n}\), and
\(\omega\in\mathbb{R}\).
The equilibrium-parameter set \(\mathcal{M}\) is then lifted to the augmented space \((x,k,u,v,\omega)\in\mathbb{R}^{3n + m + 1}\), where the following stability-boundary conditions are imposed:
\begin{subequations}
\label{eq:boundarycondition}
\begin{align}
\label{eq:opt_equilibrium}
f(x,k) &= 0
\\
\label{eq:opt_real}
D_x f(x,k)v+\omega u &= 0
\\
\label{eq:opt_imag}
D_x f(x,k)u-\omega v &= 0
\\
\label{eq:opt_normalization}
u^{T}u+v^{T}v-1 &= 0%
\end{align}%
\label{eq:opt_Constraint}%
\end{subequations}%
where Eqn. \eqref{eq:opt_equilibrium} describes the equilibrium manifold. Eqns. \eqref{eq:opt_real} and \eqref{eq:opt_imag} characterize the small-signal stability boundary. Eqn. \eqref{eq:opt_normalization} imposes eigenvector normalization.

\subsection{Feasible Parameter Domain}
To ensure that the obtained instability point is practically meaningful, we further impose engineering constraints on the parameter domain $\mathcal{K}$:
\begin{equation}
\mathcal{K}
=
\left\{
k\in\mathbb{R}^{n_k}
\mid
\underline{k}
\leq
k
\leq
\overline{k}
\right\}
\end{equation}
where $\underline{k}$ and $\overline{k}$ denote the lower and upper bounds of $k$ in \eqref{eq:opt_Constraint}, respectively. 
Here we apply the physical limits to the operating conditions and conductor parameter ranges. We also force the control parameters to fall within their loop bandwidth ranges. 

Assuming feedforward-decoupled current loops and sufficient bandwidth separation between inner and outer loops, the control loops are approximated as standard first- or second-order systems, allowing feasible parameter ranges to be analytically estimated \cite{DCparaEstimate}. This procedure is illustrated by the following, using the current loop on the RSC $q$-axis and the DC-link voltage loop as examples. The feasible ranges of the remaining control parameters can be estimated following a similar procedure and are summarized in Table~\ref{tab:control_operating_parameters} in the Appendix.

\subsubsection{RSC $q$-axis current loop}
Based on the control block in Fig.~\ref{fig:DFIG_Control_block}, applying pole-zero cancellation \cite{pole_zero_cancellation} by selecting $K_{i2}/K_{p2}=a_r$ yields the first-order closed-loop approximation:
\begin{equation}
  G_{\mathrm{cl}}(s) = \frac{b_r K_{p2}}{s+b_r K_{p2}},
\end{equation}
where $a_r=\omega_b R_r D_r^{-1}$, $b_r=\omega_b D_r^{-1}$, and $D_r=L_r-L_m^2L_s^{-1}$. 
Given a typical current-loop bandwidth specification $f\in[f_{\min},f_{\max}]$, the admissible PI gain bounds are readily estimated as
\begin{equation}
\begin{aligned}
\underline{K}_{p2} &= 2\pi b_r^{-1}f_{\min}, &\quad \overline{K}_{p2} &= 2\pi b_r^{-1}f_{\max},\\
\underline{K}_{i2} &= a_r \underline{K}_{p2}, &\quad \overline{K}_{i2} &= a_r \overline{K}_{p2}.
\end{aligned}
\end{equation}

\subsubsection{DC-Link Voltage Control Loop}
Assuming sufficiently high bandwidths, the inner current loops are approximated as constant gains. The DC-link voltage dynamics are
\begin{equation}
C\omega_b^{-1}\dot{u_{dc}} = (P_{in}-P_{out}) / u_{dc} = u_{sq}i_{gq} / u_{dc} - i_{dc}
\end{equation}
Linearizing around the steady-state operating point (denoted by subscript ``o'') and neglecting disturbances yields
\begin{equation}
\begin{aligned}
\dot{\Delta u_{dc}} &= -K_u\Delta u_{dc} + K_{dc}\Delta i_{gq}\\
K_u &= \omega_b u_{sqo}i_{gqo} / (C u_{dco}^{2})\\
K_{dc} &= \omega_b u_{sqo} / (C u_{dco})
\end{aligned}
\end{equation}
Assuming $K_{p5} \ll K_{i5}$, the closed-loop transfer function is approximated as a standard second-order system:
\begin{equation}
\begin{aligned}
T_{dc}(s)
&=
\frac{
K_{dc}\left(K_{p5}s+K_{i5}\right)
}{
s^{2}
+
\left(K_u+K_{dc}K_{p5}\right)s
+
K_{dc}K_{i5}
}\\
&\approx
\frac{\omega_n^2}
{s^2+2\zeta_{dc}\omega_n s+\omega_n^2}
\end{aligned}
\end{equation}
By matching the denominator coefficients, the outer-loop PI gains are obtained as
\begin{equation}
K_{p5} = (4\pi \zeta_{dc} f-K_u)K_{dc}^{-1} \quad 
K_{i5} = 4\pi^{2} f^{2} K_{dc}^{-1}
\end{equation}
This mapping directly yields the admissible PI gain ranges given a specified bandwidth $f\in[f_{\min},f_{\max}]$ and damping ratio $\zeta_{dc}\in[\zeta_{\min},\zeta_{\max}]$.

\subsection{Parameter-Space Metric  and Shortest Instability Path}

To quantify the small-signal instability risks of wind farms, the stability margin is defined as the shortest distance to the stability boundary within the parameter space:
\begin{equation}
\mathcal{L} = \inf_{k(\tau)} \int_{0}^{1} \sqrt{ g_{ij} \frac{dk_i}{d\tau} \frac{dk_j}{d\tau} } \,d\tau
\end{equation}
where $k$ is the parameter vector, $\tau$ is the normalized path parameter, and $g_{ij}$ is the metric tensor, with the Einstein summation convention applied.

Assuming an operating-point independent metric and separable perturbation risks along each dimension, the metric tensor $G_k$ is formulated as a constant diagonal positive-definite matrix
\begin{equation}
G_k = [g_{ij}] = \operatorname{diag} (g_1, g_2, \dots, g_{n_k}) \in \mathbb{S}_{++}^{n_k}
\end{equation}
which induces the $G_k$-norm $\|x\|_{G_k} = (g_{ij}x_i x_j)^{1/2}$. By the norm inequality for Bochner integrals \cite{inequalityforBochnerintegrals}, for any  continuously differentiable path $k(\tau)$ ($\tau\in[0,1]$) connecting the current point $k(0)$ to a boundary point $k(1)$, the path length is lower-bounded by the $G_k$-weighted endpoint displacement
\begin{equation}
\|k(1)-k(0)\|_{G_k} = (g_{ij}\Delta k_i\Delta k_j)^{1/2} \leq \mathcal{L}
\end{equation}
where $\Delta k_i = \int_{0}^{1} \frac{dk_i}{d\tau} d\tau$.

Because the parameters inherently possess different numerical scales, using the standard Euclidean metric ($G_k=I_{n_k}$) would yield biased stability margins. To ensure scale-independent evaluation, a diagonal scaling matrix is constructed from the feasible parameter ranges
\begin{equation}
S_k = \operatorname{diag} (\overline{k} - \underline{k})
\end{equation}
Let $k_0=k(0)$ denote the fixed reference parameter and $k=k(1)$ be the free boundary point to be optimized. The minimum stability margin is then defined as
\begin{equation}
\mathcal{L}^2 = \|k-k_0\|_{G_k}^2, \quad G_k = S_k^{-T} S_k^{-1}
\end{equation}

\subsection{Searching for the Shortest Instability Path in Parameter Subspaces}

In practical wind farms, some units may share identical control parameters, such that their parameter variations are not independent. To incorporate these parameter-sharing constraints, the shortest instability path is searched within a prescribed subspace
\begin{equation}
k = Tq, \quad \operatorname{rank}(T) \leq n_k
\end{equation}
where $k \in \mathbb{R}^{n_k}$ is the full parameter vector, $q \in \mathbb{R}^{n_q}$ is the subspace coordinate vector, and the columns of $T \in \mathbb{R}^{n_k \times n_q}$ span the admissible perturbation directions. Setting $T = I_{n_k}$ recovers the full-parameter search.

Integrating this subspace mapping with the stability-boundary conditions, finding the shortest instability path is formulated as the following unified optimization problem
\begin{equation}
\begin{aligned}
\min_{z} \quad & \|k-k_0\|_{G_k}^2 \\
\mathrm{s.t.} \quad & c(z) = 0 \\
& b(z) \leq 0
\end{aligned}
\end{equation}
where $z=(x,q,v,u,\omega)$ aggregates the system states, subspace coordinates, eigenvectors, and the critical angular frequency. Applying the mapping $k=Tq$, the equality constraints $c(z)$  and inequality constraints $b(z)$ are  given by
\begin{subequations}
\label{eq:constraint_definition}
\begin{align}
c(z) &=
\begin{bmatrix}
f(x,Tq)\\
J(x,Tq)v+\omega u\\
J(x,Tq)u-\omega v\\
v^{T}v+u^{T}u-1
\end{bmatrix}
= 0 
\label{eq:cz_definition} \\
b(z) &=
\begin{bmatrix}
Tq-\overline{k}\\
\underline{k}-Tq
\end{bmatrix}
\leq 0 
\label{eq:bz_definition}
\end{align}
\end{subequations}

\subsection{Structure-Exploiting Sparse Optimization }

Solving for a local optimum $z^*$ requires the iterative solution of linearized Karush--Kuhn--Tucker (KKT) systems. Their dimension scales with the number of DFIG units. Consequently, exploiting the sparsity of the constraint Jacobian $\nabla_z c(z)$ via an efficient algorithm is essential to accelerate computation and ensure scalability.
For the full-parameter search ($q=k$), applying the chain rule to the stability-boundary constraints in \eqref{eq:cz_definition} with respect to $z$ yields
%

\begin{subequations}
\label{eq:boundary_derivative}
\begin{align}
\frac{\partial (Jv+\omega u)_r}{\partial z_m}
&=
\frac{\partial J_{r\ell}}{\partial z_m}v_{\ell}
+
J_{r\ell}\frac{\partial v_{\ell}}{\partial z_m}
+
\frac{\partial \omega}{\partial z_m}u_r
+
\omega\frac{\partial u_r}{\partial z_m}
\label{eq:boundary_derivative_real}
\\
\frac{\partial (Ju-\omega v)_r}{\partial z_m}
&=
\frac{\partial J_{r\ell}}{\partial z_m}u_{\ell}
+
J_{r\ell}\frac{\partial u_{\ell}}{\partial z_m}
-
\frac{\partial \omega}{\partial z_m}v_r
-
\omega\frac{\partial v_r}{\partial z_m}
\label{eq:boundary_derivative_imag}
\end{align}
\end{subequations}
where $r$ and $\ell$ index the rows and columns of $J$ (with Einstein summation over $\ell$), and $m$ indexes the optimization vector $z$. Since $f$ and $J$ are independent of $v, u$, and $\omega$, $\nabla_z c(z)$ exhibits the following block-sparse structure:
\begin{equation}
\nabla_z c(z)=
\begin{bmatrix}
J & D_kf & 0 & 0 & 0\\
D_x(Jv) & D_k(Jv) & J & \omega I & u\\
D_x(Ju) & D_k(Ju) & -\omega I & J & -v\\
0 & 0 & 2v^T & 2u^T & 0
\end{bmatrix}
\end{equation}
Furthermore, each nonzero sub-block of $\nabla_z c(z)$ has its own specific structure, as detailed below.
\subsubsection{Diagonal and Vector Blocks}
The blocks $\pm\omega I$ are purely diagonal, while $u, -v \in \mathbb{R}^{n_x}$ and $2v^T, 2u^T$ are dense column and row vectors, respectively. 
\subsubsection{First-Order Jacobian Blocks}
The state Jacobian $J = \partial f / \partial x$ is itself structurally sparse. Based on \eqref{eq:subsystem_representation}, it admits the following block-sparse partition:
\begin{equation}
\setlength{\arraycolsep}{3pt}
\resizebox{0.88\linewidth}{!}{$\displaystyle
J =
\begin{bmatrix}
J_{DD}(x_D,k_D) & J_{DT} & 0 \\
J_{TD} & J_{TT} & J_{TL} \\
0 & J_{LT}(k_L) & J_{LL}(k_L)
\end{bmatrix}
=
\begin{bmatrix}
\partial f_D\!/\!\partial x_D & \partial f_D\!/\!\partial x_T & 0 \\
\partial f_T\!/\!\partial x_D & \partial f_T\!/\!\partial x_T & \partial f_T\!/\!\partial x_L \\
0 & \partial f_L\!/\!\partial x_T & \partial f_L\!/\!\partial x_L
\end{bmatrix}
$}
\label{eq:Jacobian}
\end{equation}
where $J_{DT}$ is constant, $J_{TD}, J_{TT}$, and $J_{TL}$ are uniquely fixed by the topology and inter-turbine cable parameters according to \eqref{eq:elimination}. Thus, all four blocks are independent of both $x$ and $k$, and can be precomputed prior to optimization. Meanwhile, $J_{LT}$ and $J_{LL}$ arise from the farm’s conductor dynamics $f_L$ and depend solely on the external line parameters $k_L$.
In contrast, $J_{DD} = \oplus_{j=1}^{Na} J_{D,j}(x_{D,j}, k_{D,j})$ is block-diagonal, where $\oplus$ denotes the matrix direct sum. Each DFIG's Jacobian $J_{D,j} = \partial f_{D,j} / \partial x_{D,j}$ depends on its own states $x_{D,j}$ and parameters $k_{D,j}$.
Therefore, each diagonal block can be evaluated independently.
Similarly, the parameter Jacobian $D_k f$ has its own sparse structure whose details are omitted here for brevity.
\subsubsection{Second-Order Derivative Blocks}
Evaluating second-order blocks requires further differentiation of the system Jacobian. Let $\mathcal{T}^x \in \mathbb{R}^{n_x \times n_x \times n_x}$ and $\mathcal{T}^k \in \mathbb{R}^{n_x \times n_x \times n_k}$ denote the state- and parameter-sensitivity tensors of $J$, respectively, whose $(r, \ell, m)$-th entries are given by $\mathcal{T}^x_{r\ell m} = \partial J_{r\ell}/\partial x_m$ and $\mathcal{T}^k_{r\ell m} = \partial J_{r\ell}/\partial k_m$.
%
%
The remaining second-order blocks can be explicitly evaluated via tensor contractions
\begin{subequations}
\label{eq:jacobian_sensitivity_tensor}
\begin{align}
[D_x(Jv)]_{rm} &= \mathcal{T}^x_{r\ell m} v_\ell &\quad [D_x(Ju)]_{rm} &= \mathcal{T}^x_{r\ell m} u_\ell \\
[D_k(Jv)]_{rm} &= \mathcal{T}^k_{r\ell m} v_\ell &\quad [D_k(Ju)]_{rm} &= \mathcal{T}^k_{r\ell m} u_\ell
\end{align}
\end{subequations}
While direct contraction of the large third-order tensors poses the primary computational bottleneck, the sparse structure and localized dependencies in \eqref{eq:Jacobian} substantially reduce this overhead. Take $D_x(Jv)$ as an example (partitioning $v=[v_{D,1}^{T},\ldots,v_{D,N_a}^{T},v_T^{T},v_L^{T}]^{T}$ consistently with $x$)
\begin{equation}
\label{eq:local_state_contraction}
D_x(Jv)=
\begin{bmatrix}
\oplus_{j=1}^{N_a}
D_{x_{D,j}}(J_{D,j}v_{D,j}) & 0 \\
0 & 0 
\end{bmatrix}
\end{equation}
This decouples the global contraction into $N_a$ local contractions of fixed dimension $d_0$, lowering the complexity from $\mathcal{O}(n_x^3)$ to $\mathcal{O}(N_a d_0^3)$. Since $d_0$ is fixed and $n_x$ scales linearly with $N_a$, the contraction complexity is reduced from $\mathcal{O}(N_a^3)$ to $\mathcal{O}(N_a)$.
The remaining blocks $D_x(Ju)$, $D_k(Jv)$, and $D_k(Ju)$ are evaluated via similar procedures.

\begin{figure*}[!tb]
    \centering    \includegraphics[width=0.8\linewidth]{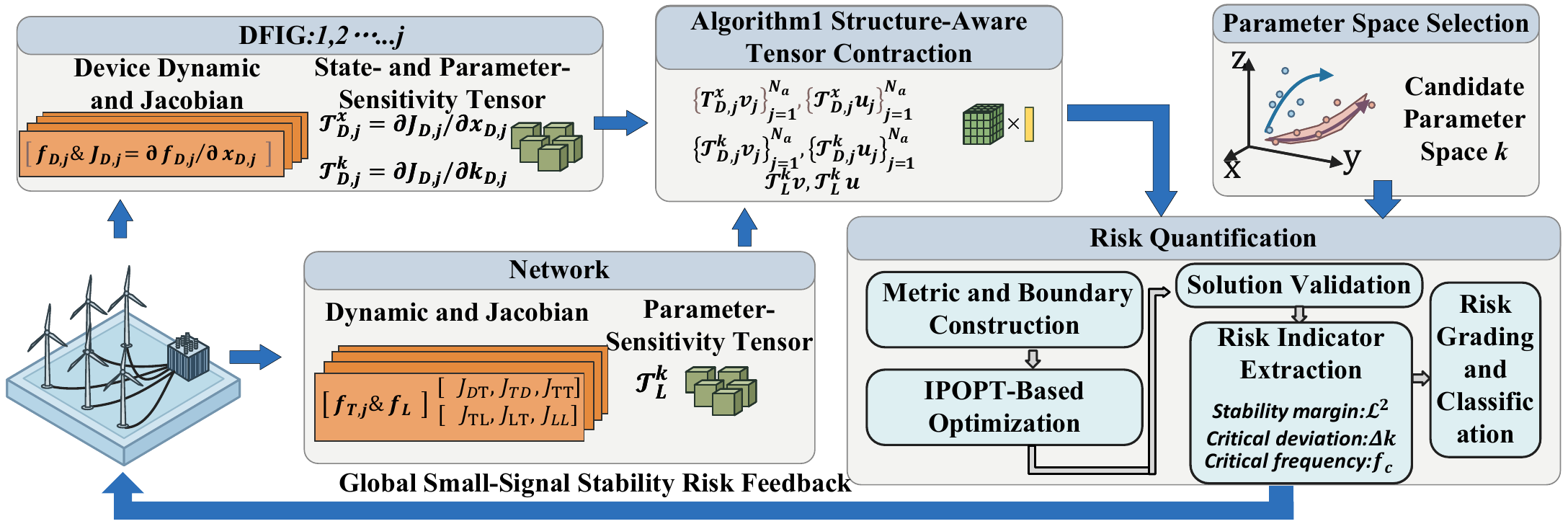}
    \caption{The proposed small-signal instability risk quantification framework.}
\label{fig:risk_framework}
\end{figure*}

Exploiting these  sparsity properties, Algorithm \ref{alg:SATC} is developed to efficiently execute the structure-aware tensor contractions. 
It only requires local components from each device $j$: the local Jacobian ($J_{D,j} = \partial f_{D,j}/\partial x_{D,j}$), state-sensitivity tensor ($\mathcal{T}^x_{D,j} = \partial J_{D,j}/\partial x_{D,j}$), and parameter-sensitivity tensor ($\mathcal{T}^k_{D,j} = \partial J_{D,j}/\partial k_{D,j}$). 
As illustrated in Fig.~\ref{fig:risk_framework}, within a selected parameter subspace, Algorithm \ref{alg:SATC} prepares stability constraints and their Jacobian. The subsequent IPOPT optimizer solves explicit risk indicators---the stability margin $\mathcal{L}^2$, critical deviation $\Delta k$, and critical frequency $f_c$. 

\begin{algorithm}[!tb]
\caption{Structure-Aware Tensor Contraction (SATC)}
\label{alg:SATC}
\renewcommand{\algorithmicrequire}{\textbf{Input:}}
    \renewcommand{\algorithmicensure}{\textbf{Output:}}
\begin{algorithmic}[1]
\Require 
$z=[x^{\mathrm T},k^{\mathrm T},
v^{\mathrm T},u^{\mathrm T},\omega]^{\mathrm T}$
\Ensure $c$ and $\nabla_{z}c$

\State Partition $z$ into
$\{x_{D,j},x_{T,j},v_{D,j},v_{T,j},
u_{D,j},u_{T,j}\}_{j=1}^{N_a}$
and $x_L,v_L,u_L$, with matching state
and eigenvector indices;
partition $k$ into $\{k_{D,j}\}_{j=1}^{N_a}$ and $k_L$.

\State Dynamic equations:
\For{$j=1,\ldots,N_a$}
    \State Compute $f_{D,j}$,$f_{T,j}$
\EndFor
\State $f_L\gets f_L(x_T,x_L,k_L)$

\State System Jacobian:
\State Obtain $J_{DT},J_{TD},J_{TT},J_{TL}$
from the  network model
\State Compute $J_{LT},J_{LL}$ using $k_L$.

\State Compute $\mathcal T_L^k=
\partial [\,0,\ J_{LT},\ J_{LL}\,]/\partial k_L$
\For{$j=1,\ldots,N_a$}
    \State Compute $J_{D,j},
    \mathcal T^x_{D,j},
    \mathcal T^k_{D,j}$
\EndFor

\State $f\gets \{f_{D,j},f_{T,j}\}_{j=1}^{N_a},f_L$
\State $J\gets \{J_{D,j}\}_{j=1}^{N_a},
J_{DT},J_{TD},J_{TT},J_{TL},J_{LT},J_{LL}$

\State Augmented constraints:
\State $c(z)\gets f,\ Jv+\omega u,\ Ju-\omega v,\
v^{\mathrm T}v+u^{\mathrm T}u-1$

\State Parameter derivatives:
\State $D_k f\gets
\{\partial f_{D,j}/\partial k_{D,j}\}_{j=1}^{N_a},
\partial f_L/\partial k_L$

\State State-related tensor contractions:
\State $D_x(Jv)\gets
\{\mathcal T^x_{D,j}v_{D,j}\}_{j=1}^{N_a}$
\State $D_x(Ju)\gets
\{\mathcal T^x_{D,j}u_{D,j}\}_{j=1}^{N_a}$

\State Parameter-related tensor contractions:
\State $D_k(Jv)\gets
\{\mathcal T^k_{D,j}v_{D,j}\}_{j=1}^{N_a},
\mathcal T_L^k v$
\State $D_k(Ju)\gets
\{\mathcal T^k_{D,j}u_{D,j}\}_{j=1}^{N_a},
\mathcal T_L^k u$

\State Construct $\nabla_{z}c$ 
\State \Return $c(z),\nabla_{z}c$

\end{algorithmic}
\end{algorithm}

\begin{figure}[!tb]
    \centering    \includegraphics[width=1\linewidth]{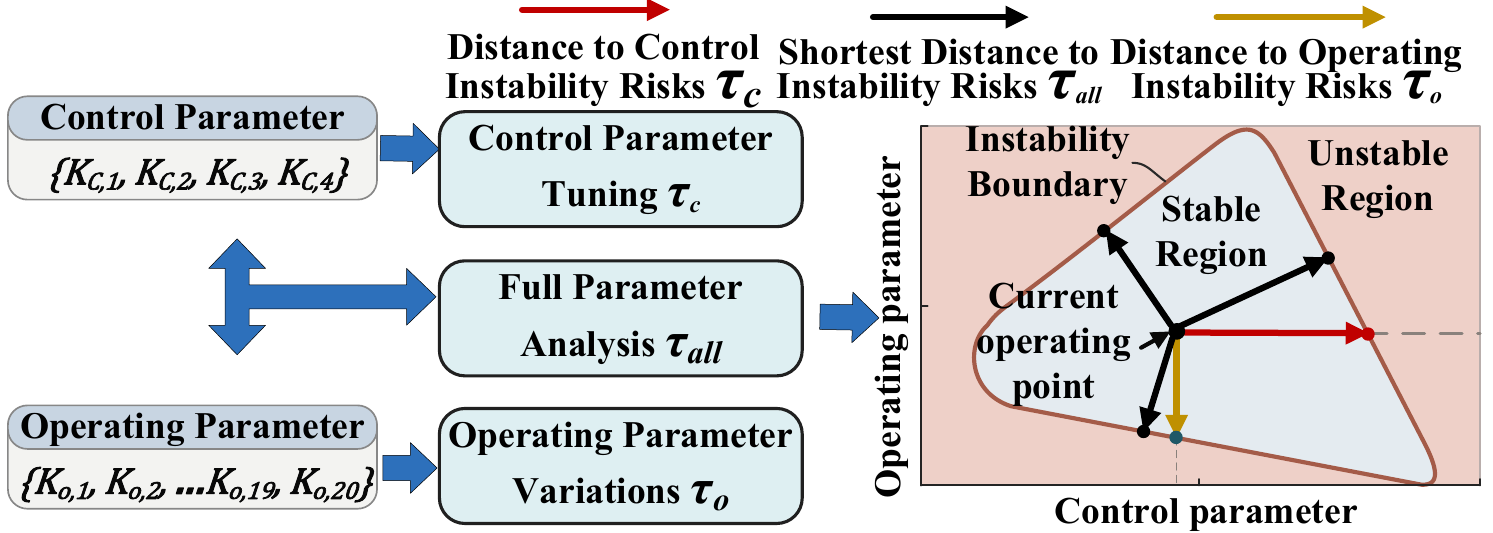}
\caption{Three-perspective instability risk search in parameter spaces}
\label{fig:Three-perspective instability risk search in parameter spaces}
\end{figure}

\section{Numerical results}
\label{sec:Numerical results}
In this section, we first validate the proposed framework via low-dimensional parameter sweeps on small-scale systems ($\eta = [2], [3]$). Then, we present detailed global risk evaluations for a 20-unit, four-feeder wind farm ($\eta = [5, 5, 5, 5]$). We quantify global risks from three perspectives: full-parameter analysis, control parameter tuning, and operating condition variation. 
As depicted in Fig.~\ref{fig:Three-perspective instability risk search in parameter spaces}, the full-parameter analysis ($\tau_{all}$) establishes a global instability risk profile. The tuning margin of the control parameter ($\tau_{c}$) under fixed operating conditions can guide the design of the planning parameters. The operating condition variation margin ($\tau_{o}$) with fixed control parameters can guide operational risk mitigation.
Finally, to demonstrate the scalability of the proposed framework, we report the runtime for wind farms of sizes ranging from 2 to 100 units.  All computations are conducted in MATLAB R2024b (Intel Core i9-14900KF, 128 GB RAM), with the shortest instability paths solved via IPOPT~\cite{IPOPT}.

\subsection{Visualization in Low-Dimensional Parameter-Space}
To visualize high-risk paths, low-dimensional parameter sweeps are performed on two- and three-unit systems ($\eta=[2]$ and $\eta=[3]$). The grid-side reactive power references $Q_{gref}$ (nominal $Q_{gref}=0$) are selected as the sweeping parameters due to their important role in voltage regulation.

\begin{figure}[!tb]
\centering
\includegraphics[width=1\linewidth]
    {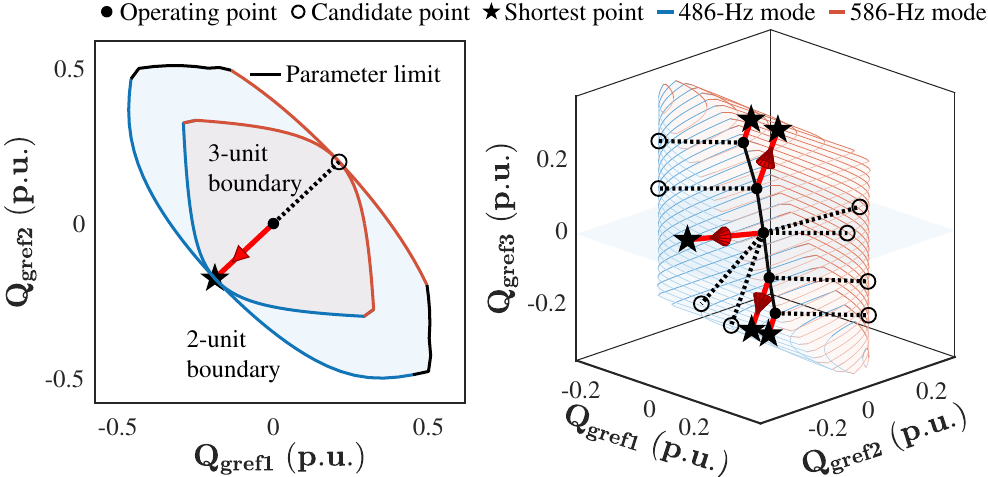}%
\label{fig:Sweep2D3D_modal_lines_combined}
\caption{
Visual Validation:  \(Q_{gref,1}-Q_{gref,2}\) space sweep;  \(Q_{gref,1}-Q_{gref,2}-Q_{gref,3}\) space sweep.
}
\label{fig:Validation_Scan}
\end{figure}

\begin{figure}[!tb]
\centering
\subfloat[Into the stable region]{%
    \includegraphics[width=0.5\linewidth]
    {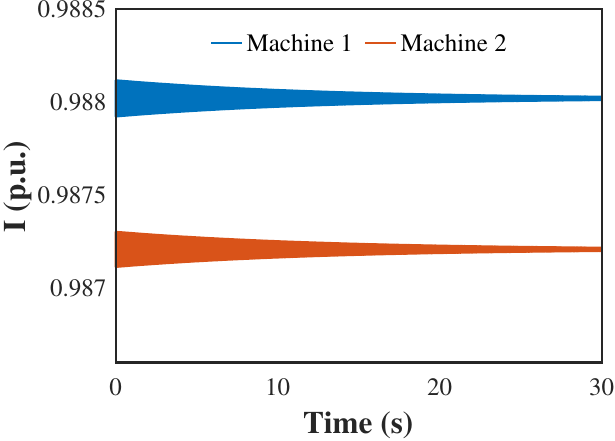}%
    \label{fig:Validation_stable}
}
\subfloat[Outside the stable region]{%
    \includegraphics[width=0.5\linewidth]
    {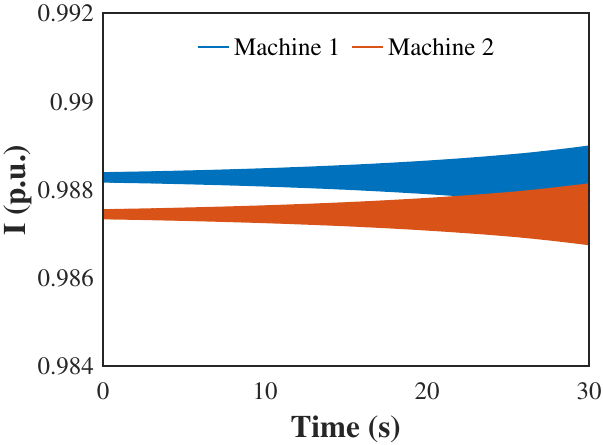}%
    \label{fig:Validation_unstable}
}

\caption{
Validation of the shortest instability path under a $1\%$ perturbation.
}
\label{fig:Validation}

\end{figure}

%
In the 2D $Q_{gref,1}$--$Q_{gref,2}$ planar sweep (Fig.~\ref{fig:Validation_Scan}, left), the stability region of the 3-unit system is much smaller than that of the 2-unit system, showing a strong inter-unit coupling that can shrink the stable region. 
Starting from the nominal operating point, the proposed model precisely computes multiple local instability paths (dotted lines) terminating at candidate points ($\circ$), and identifies the shortest path (red arrow) towards the exact critical point ($\star$). Time-domain simulations conducted near the critical point confirm the identified stability boundary: along the shortest path, a $1\%$ perturbation into the stable region yields decaying oscillations (Fig.~\ref{fig:Validation_stable}), whereas a $1\%$ perturbation outside the region triggers diverging oscillations (Fig.~\ref{fig:Validation_unstable}).

In the three-unit system, searching within the 3D $Q_{gref,1}$--$Q_{gref,2}$--$Q_{gref,3}$ space (Fig.~\ref{fig:Validation_Scan}, right) shows that the third unit introduces richer directions for the shortest instability path and may yield smaller stability margins than considering only the $Q_{gref,1}$--$Q_{gref,2}$ plane.
\emph{It demonstrates that planar sweeps provide only conditional stability margins, whereas multi-parameter variations can expose higher risks.}

\subsection{Global Instability Risks in the Full-Parameter Space}

\begin{figure*}[!tb]
\centering
\subfloat[Six categories of interaction risks (M1--M6) identified via participation factors]
{%
    \includegraphics[width=0.6\linewidth]{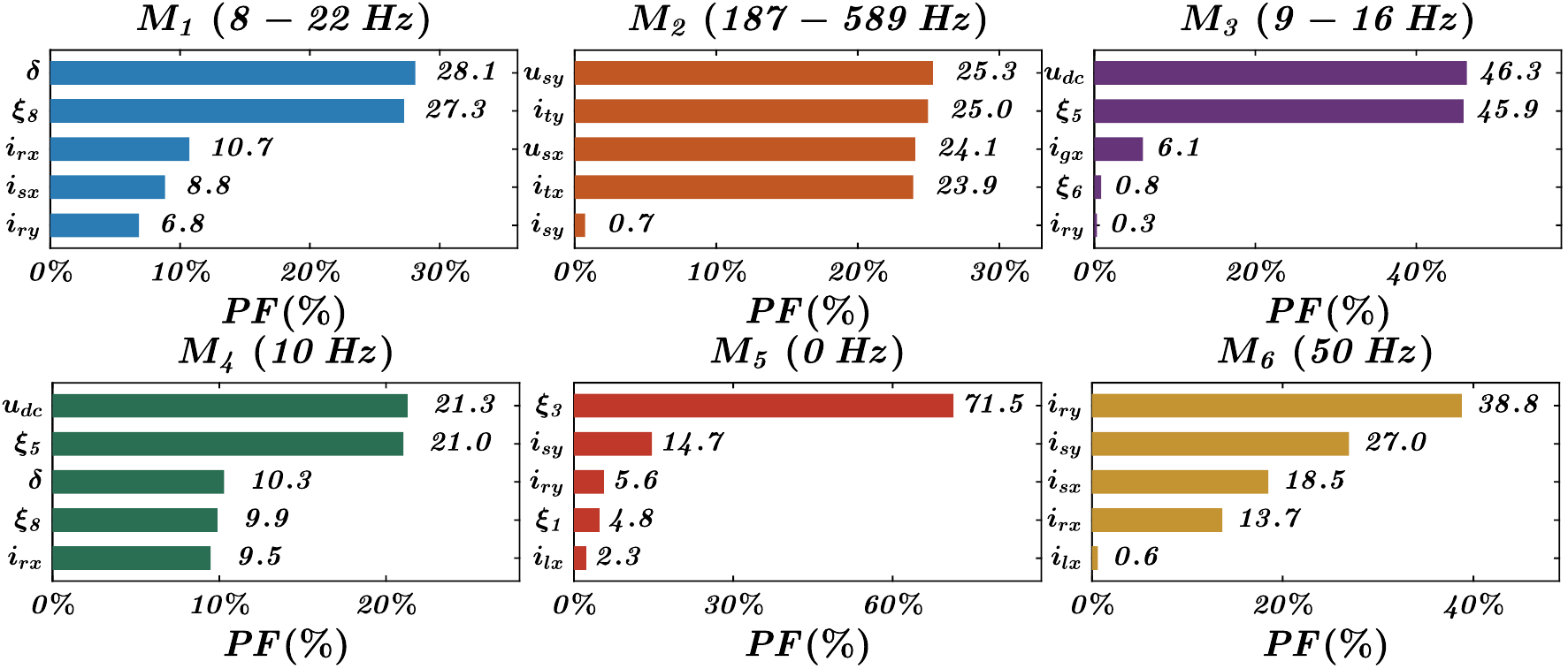}%
    \label{fig:participation_factors_Full_Parameter_Space}%
}
\subfloat[ Minimum-margin instability points and risk zones]{%
    \includegraphics[width=0.4\linewidth]{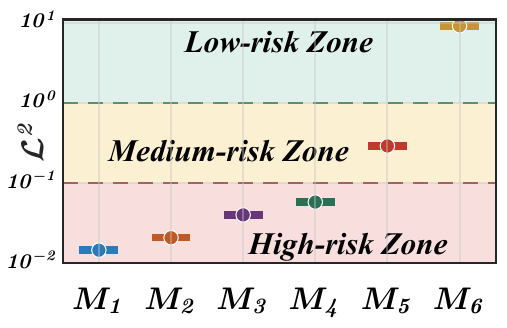}%
    \label{fig:minimum_margin_and_risk_zones}%
}
\caption{Global broadband small-signal instability risk profile of the granular 20-unit DFIG wind farm.}
\label{fig:risk_profiling_Full_Parameter_Space}
\end{figure*}

Extending beyond small-scale systems, the proposed method is applied to a 20-unit (four-feeder, $\eta=[5,5,5,5]$) wind farm. 
Let $k_{c,m} = [ K_{p1}^{(m)}, K_{i1}^{(m)}, \dots, K_{p8}^{(m)}, K_{i8}^{(m)} ]^{\mathrm{T}} \in \mathbb{R}^{16}$ be the control parameter vector shared by the five DFIGs on the $m$-th feeder ($m=1,\dots,4$), where subscripts $1,\dots,8$ indicate the respective PI loops. Let $k_{o,j} = [ P_{m,j}, Q_{s,j}, Q_{g,j} ]^{\mathrm{T}} \in \mathbb{R}^3$ be the operational parameter vector of the $j$-th DFIG ($j=1,\dots,20$). The cross-feeder control and operational vectors are stacked as $k_c = [k_{c,1}^{\mathrm{T}}, \dots, k_{c,4}^{\mathrm{T}}]^{\mathrm{T}} \in \mathbb{R}^{64}$ and $k_o = [k_{o,1}^{\mathrm{T}}, \dots, k_{o,20}^{\mathrm{T}}]^{\mathrm{T}} \in \mathbb{R}^{60}$, respectively. Thus, the full-parameter vector for the entire wind farm is $k = \left[ k_c^{\mathrm{T}}, k_o^{\mathrm{T}} \right]^{\mathrm{T}} \in \mathbb{R}^{124}$. 
Meanwhile, the $j$-th DFIG state vector $x_{D,j} \in \mathbb{R}^{19}$, the $j$-th transformer state vector $x_{T,j} \in \mathbb{R}^{2}$, and the grid-interface state vector $x_{net} = [i_{lx}, i_{ly}, u_{lx}, u_{ly}]^{\mathrm{T}} \in \mathbb{R}^{4}$ (comprising conductor currents and PCC voltages) together form the overall state vector $x  \in \mathbb{R}^{424}$. 


We first select a stable operating point for all DFIGs as an initial point to the proposed optimization framework. It can vary in the range $P_m \in [0.1, 1.0]\text{ p.u}$. We also fix the wind farm's short-circuit ratio (SCR) between 1.7 and 4.3 as a predefined condition. At each stable operating point, the full parameter vector $k \in \mathbb{R}^{124}$ is jointly optimized to identify the instability risks and their corresponding varying directions. Fig. \ref{fig:risk_profiling_Full_Parameter_Space} summarizes the global profile of the instability risks in the wind farm system.
By aggregating the participation factors (PFs) of homologous states across all 20 DFIGs (e.g., the PF of $\delta$ is the sum of all individual $\delta_j$ ), Fig. \ref{fig:participation_factors_Full_Parameter_Space} reveals the dominant components of the instability modes, classifying all potential instability risks into six categories (M1--M6).
Specifically, 
\begin{enumerate}
    \item M1 is a sub-synchronous oscillation (SSO, $8\sim22$ Hz) dominated by the PLL ($\delta, \xi_8$).
    \item M2 is a high-frequency oscillation (HFO) governed by the terminal LCL filter ($u_{sx}, u_{sy}, i_{tx}, i_{ty}$).
    \item M3 is an SSO ($9\sim16$ Hz) driven by the DC-link voltage loop ($u_{dc}, \xi_5$).
    \item M4 is an SSO ($\sim 10$ Hz) induced by the coupling interactions between PLL and DC-link ($\delta, \xi_8, u_{dc}, \xi_5$).
    \item M5 is a real eigenvalue instability from the stator reactive-power $Q_s$ loop ($\xi_3$).
    \item M6 is a near-fundamental-frequency ($\sim 50$ Hz) oscillation dominated by flux dynamics ($i_{sx}, i_{sy}, i_{rx}, i_{ry}$).
\end{enumerate}
Fig. \ref{fig:minimum_margin_and_risk_zones} further illustrates the minimum margin for each mode. M1–M4 fall into the High-risk Zone. M5 belongs to the Medium-risk Zone. 
M6 is in the Low-risk Zone, which appears at the fundamental frequency in the $dq$-frame. 
Literature \cite{fundamental_frequency_mode1,fundamental_frequency_mode2} suggests that {near-fundamental-frequency damping is sensitive to flux orientation and the rotor current loop. Thus, neglecting flux and rotor current loop dynamics can mislead stability risk evaluation.} 
These results demonstrate the capability of the proposed method and picture a global view of potential instability risks in this 20-unit wind farm system.

\begin{figure}[!tb]
\centering
\subfloat[Intra-feeder risk on feeder 2.]
{%
\includegraphics[width=0.9\linewidth]{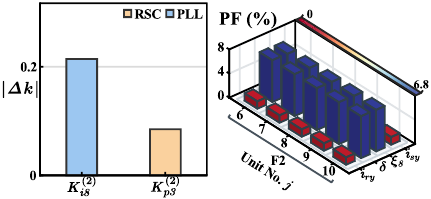}
\label{fig:M1_1}
}
\\
\subfloat[Inter-feeder risk across multiple feeders.]
{%
\includegraphics[width=0.9\linewidth]{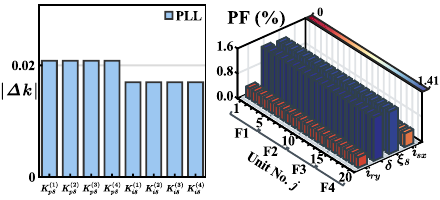}
\label{fig:M1_2}
}
\caption{M1: critical parameter deviations $\vert{}\Delta k\vert{}$ and participation factors (PFs).}
\label{fig:M1_AllControlParameter}
\end{figure}
\begin{figure}[!tb]
\centering
\subfloat[Intra-feeder risk on feeder 2.]{%
\includegraphics[width=0.9\linewidth]{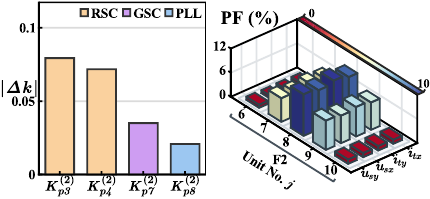}
\label{fig:M2_1}
}
\\
\subfloat[Inter-feeder risk across multiple feeders.]{%
\includegraphics[width=0.9\linewidth]{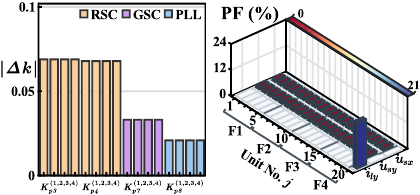}
\label{fig:M2_2}
}
\caption{M2: critical parameter deviations $\vert{}\Delta k\vert{}$ and participation factors (PFs).}
\label{fig:M2_AllControlParameter}
\end{figure}
\begin{figure}[!tb]
\centering
\includegraphics[width=0.9\linewidth]{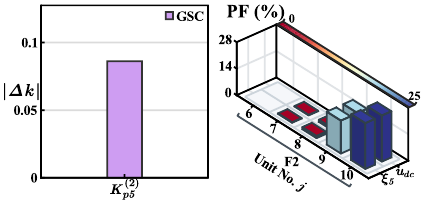}
\caption{M3 (intra-feeder risk on feeder 2): critical parameter deviations $\vert{}\Delta k\vert{}$ and participation factors (PFs).}
\label{fig:M3_1}
\end{figure}
\begin{figure}[!tb]
\centering
\subfloat[Intra-feeder risk on feeder 2.]{%
\includegraphics[width=0.9\linewidth]{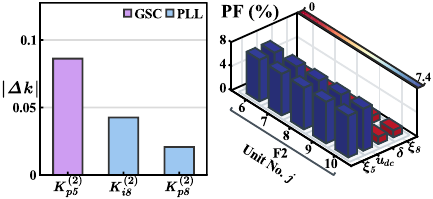}
\label{fig:M4_1}
}
\\
\subfloat[Inter-feeder risk across feeder 2 and feeder 3.]{%
\includegraphics[width=0.9\linewidth]{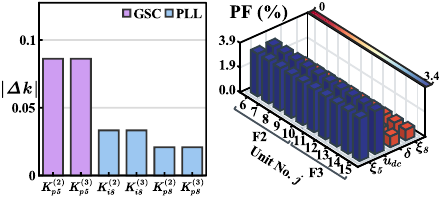}
\label{fig:M4_2}
}
\caption{M4: critical parameter deviations $\vert{}\Delta k\vert{}$ and participation factors (PFs). 
}
\label{fig:M4_AllControlParameter}
\end{figure}
\begin{figure}[!tb]
\centering
\includegraphics[width=0.9\linewidth]{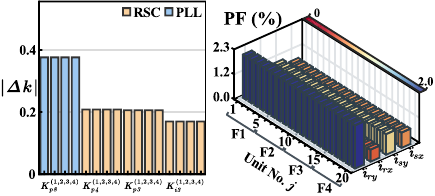}
\caption{
M6 (inter-feeder risk across multiple feeders): critical parameter deviations $\vert{}\Delta k\vert{}$ and participation factors (PFs).
}
\label{fig:M6_1}
\end{figure}

\subsection{Instability Risks in Control Parameter Subspace}
Fixing the operating conditions ($P_m$, SCR), this subsection reduces the decision variables to $k_c \in\mathbb{R}^{64}$. 
The proposed method reveals that adjusting control parameters simply based on bandwidth requirements cannot quarantine small-signal instability. The bandwidth-constrained optimization located risks M1–M4 and M6, leaving M5 untriggered. These risks (detailed in Figs.~\ref{fig:M1_AllControlParameter}--\ref{fig:M6_1} via $|\Delta k|$ and PFs) span the sub-synchronous, fundamental, and high-frequency bands, exhibiting both intra-feeder and inter-feeder characteristics.

\subsubsection{Intra-feeder Risks}
We select Feeder 2 as an example to illustrate intra-feeder risks. The proposed method identifies four intra-feeder instability risks, including M1, M2, M3, and M4 (Fig.~\ref{fig:M1_1}, \ref{fig:M2_1}, \ref{fig:M3_1}, \ref{fig:M4_1}). They exhibit different locational sensitivities. For example, M1 and M4 are shown to be insensitive along the entire feeder. M2 is aroused in the middle of the feeder, e.g., units 7, 8, and 9 in Fig.~\ref{fig:M2_1}.  And M3 is only triggered at the tail of the feeder, e.g., units 9 and 10 in Fig.~\ref{fig:M3_1}. 



Although strong oscillatory coupling between parallel-connected wind turbines has been reported for specific SSO and medium-frequency oscillation modes \cite{Multiunit_interaction1}, {our results show that collective modal participation also emerges in series-connected wind turbines along a radial feeder for both SSO and HFO bands. On the other hand, identical control parameters in different wind turbines of the same feeder do not necessarily lead to equal participation: the HFO in M2 predominantly involves mid-feeder units, whereas the DVC-induced oscillation in M3 is only found at the feeder end.
}
\subsubsection{Inter-feeder Risks}
The proposed method also identifies four inter-feeder instability risks, including M1, M2, M4, and M6 (Fig.~\ref{fig:M1_2}, \ref{fig:M2_2}, \ref{fig:M4_2}, \ref{fig:M6_1}).

For the inter-feeder M1 risk (Fig.~\ref{fig:M1_2}), the global stability margin of all 20 units is much smaller than that of the single feeder units, which can be seen from $\vert{}\Delta k\vert{}$ in Fig.~\ref{fig:M1_1} and \ref{fig:M1_2}. This indicates a potential synergistic effect. To further verify this result, we adjust the PLL parameters on one feeder and monitor the stability margin change on another feeder. Taking Feeders 1 and 2 as an example, Fig.~\ref{fig:EvolutionofFeeder 1'sPLL} shows that when Feeder 2's PLL operates in a low-damping region, cross-feeder variations can substantially reduce Feeder 1's margin. 



For the inter-feeder M2 risk (Fig.~\ref{fig:M2_2}), simultaneously adjusting $K_{p3}$, $K_{p4}$, $K_{p7}$, and $K_{p8}$ across all feeders can excite a farm-wide resonance with the outgoing transmission line current $i_{ly}$, indicating potential risk propagation into the receiving-end system. 

For M4 risk, simultaneous adjustments of DVC and PLL parameters across Feeder 2 and Feeder 3 can induce an SSO engaging all ten DFIGs ($j=6$--$15$, Fig.~\ref{fig:M4_2}).


For M6 risk (Fig.~\ref{fig:M6_1}), the rotor and stator currents ($i_{ry}, i_{rx}, i_{sy}, i_{sx}$) can participate  across all 20 DFIGs. But its large stability margin makes it uncommon to occur in practice.

{These inter-feeder risk profiles indicate that joint parameter variations can trigger farm-wide oscillations, reduce stability margins, increase instability risks, and cause pronounced impacts on the receiving-end system.}

\subsubsection{Evolution of Instability Risks}
\begin{figure*}[!tb]
\centering

\begin{minipage}[]{0.292\textwidth}
    \vspace{0pt}
    \centering
    \includegraphics[width=\linewidth]
    {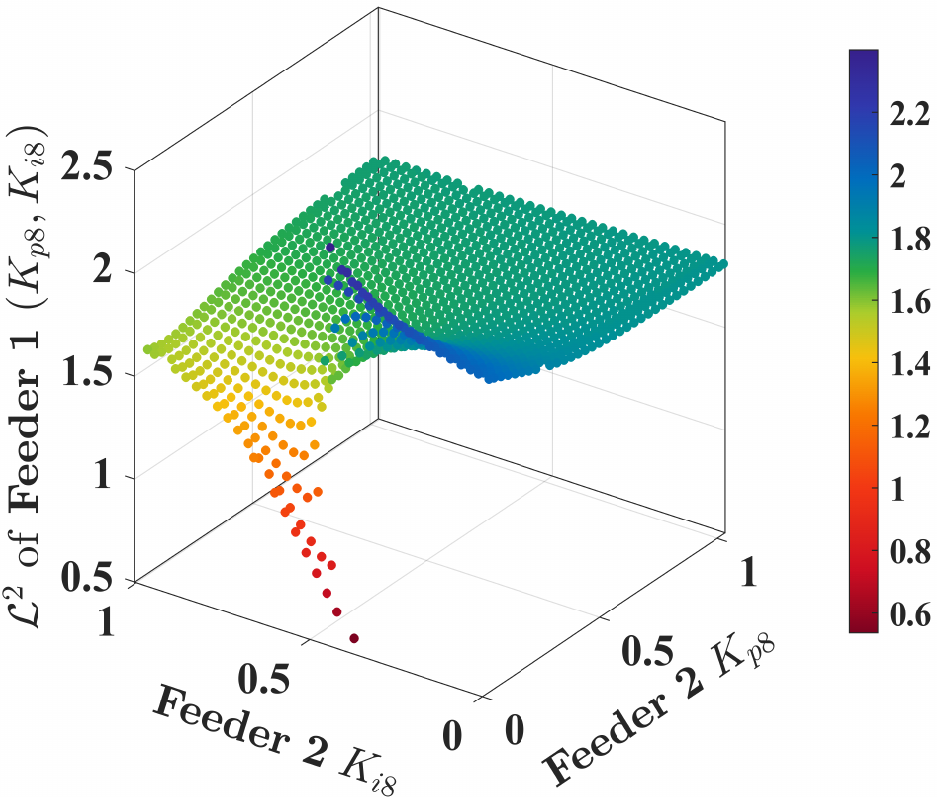}

    \caption{ 
    $\mathcal{L}^2$ for Feeder 1's PLL ($K_{p8}$, $K_{i8}$).}
    \label{fig:EvolutionofFeeder 1'sPLL}
\end{minipage}%
\begin{minipage}[]{0.708\textwidth}
    \vspace{0pt}
    \centering

    \subfloat[SCR = 1.7]{%
        \includegraphics[width=0.33\linewidth]
        {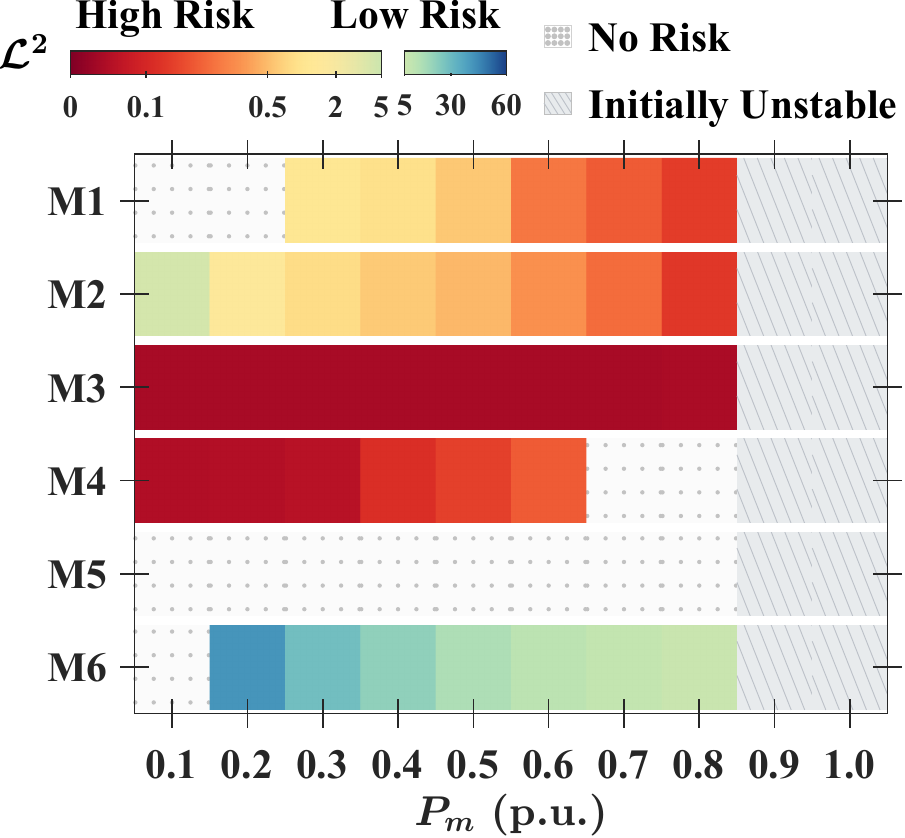}%
        \label{fig:SCR_1.73}%
    }%
    \subfloat[SCR = 2.1]{%
        \includegraphics[width=0.33\linewidth]
        {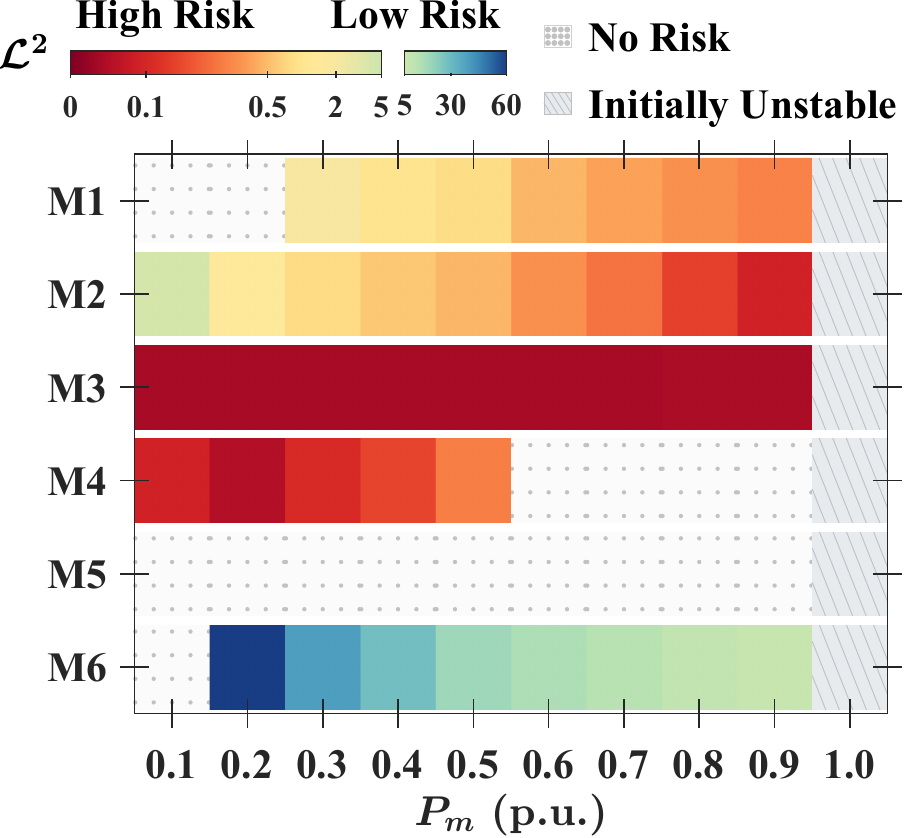}%
        \label{fig:SCR_2.17}%
    }%
    \subfloat[SCR = 4.3]{%
        \includegraphics[width=0.33\linewidth]
        {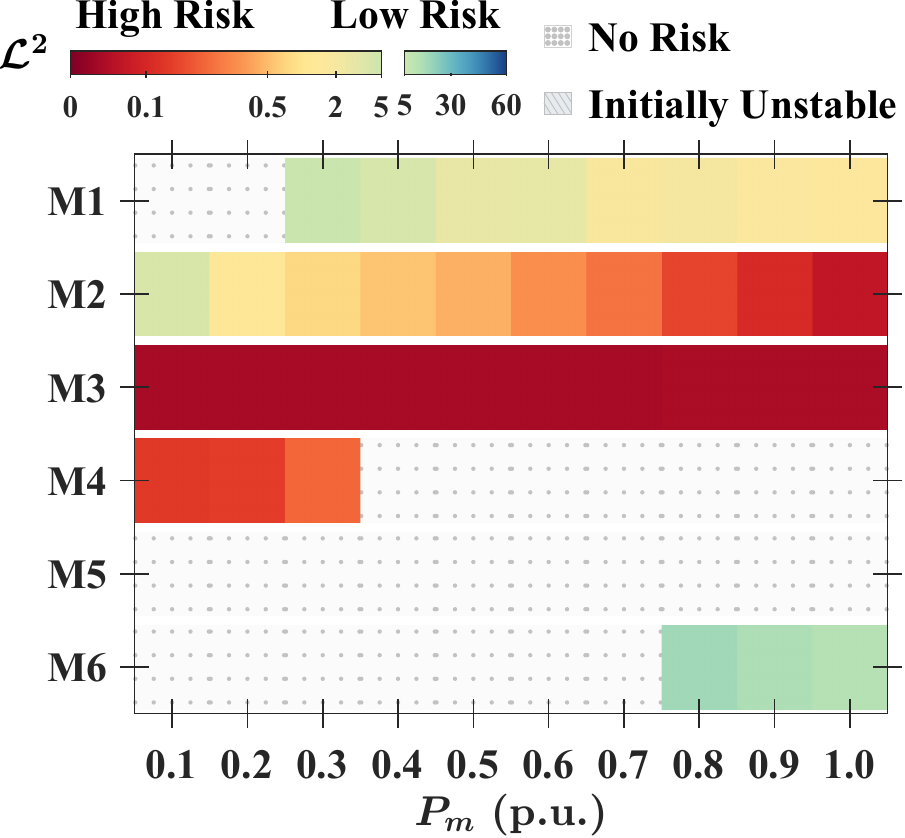}%
        \label{fig:SCR_4.34}%
    }%

    \caption{Evolution of different instability risks with active power.
    }
    \label{fig:EvolutionofInstabilityRisks}
\end{minipage}

\end{figure*}

The above identified risks (M1--M4, M6) do not remain invariant across various operating conditions.
%
Fig.~\ref{fig:EvolutionofInstabilityRisks} shows the evolution of each risk category with $P_m$ across different SCRs. Color shading indicates risk severity ($\mathcal{L}^2$); dotted and hatched regions denote no-risk and initially unstable states, respectively.

%
%
Regarding different grid strengths, a higher SCR effectively mitigates the M1 risk. Moreover, a stronger grid narrows the risk-prone operating zones for M4 and M6 while enhancing their stability margins—an improvement especially pronounced for M6 due to its high SCR sensitivity. In contrast, the risks of M2 and M3  remain virtually unaffected by SCR.

Regarding active power variations, M1, M2, and M6 deteriorate as $P_m$ increases. 
Conversely, M4 follows an opposite trend, with its risk gradually declining at higher power output levels. 
In stark contrast, M3 exhibits marked insensitivity to $P_m$, maintaining a relatively constant risk.


{These results provide a comprehensive view of how different instability risks evolve across operating conditions, offering practical guidance for controller parameter tuning under varying regimes.}

\subsection{
Instability Risks in Active-Power Subspace}

Beyond control parameters, practical variations of active power can also induce instability risks \cite{SCRPLL}. Using a uniform light-load profile ($P_{m,j}=0.1$ p.u.) as the reference baseline, this section evaluates these risks within the 20-dimensional active-power subspace $k_{o,Pm} \in \mathbb{R}^{20}$ (extracted from the  operating vector $k_{o}$) for the identical wind farm ($\eta=[5, 5, 5, 5]$).

\begin{figure}[!tb]
\centering
\subfloat[M1 SSO (20 \text{Hz})\\ $Q_{s,j} {=} Q_{g,j} {=} 0\text{ p.u.}, f_{\mathrm{pll}}{=}34\ \text{Hz}$]{%

    \includegraphics[width=0.5\linewidth]
    {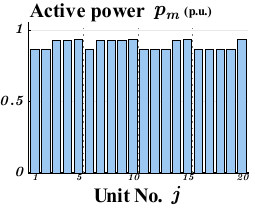}
     \label{fig:PLL34_Q0_subsync_increasing}
}
\subfloat[M5 real eigenvalue instability (0 \text{Hz}) \\ $Q_{s,j} {=} Q_{g,j} {=} 0\text{ p.u.}, f_{\mathrm{pll}}=11$ Hz]{%
    \includegraphics[width=0.5\linewidth]
    {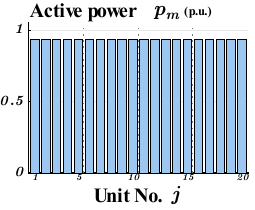}%
    \label{fig:PLL11_Q0_static}
}
\par
\subfloat[M1 SSO (21 \text{Hz}) \\ $Q_{s,j} {=} Q_{g,j} {=} 0.05\text{ p.u.}, f_{\mathrm{pll}}{=}34\ \text{Hz}$]{%
    \includegraphics[width=0.5\linewidth]
    {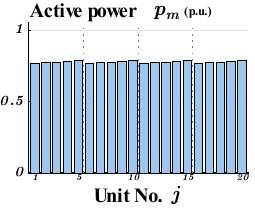}%
    \label{fig:PLL34_Q005_subsync_increasing}
}
\subfloat[M2 HFO (580 \text{Hz}) \\ $Q_{s,j} {=} Q_{g,j} {=} 0.05\text{ p.u.}, f_{\mathrm{pll}}{=}34\ \text{Hz}$]{%
    \includegraphics[width=0.5\linewidth]
    {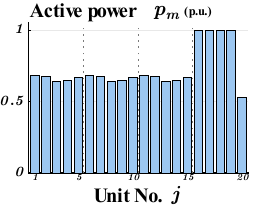}%
    \label{fig:PLL34_Q005_high_frequency}
}
\caption{
Critical active-power dispatch patterns at the instability points under different scenarios.
}
\end{figure}

Under a weak grid (SCR=1.7) with zero reactive power ($Q_{s,j} = Q_{g,j} = 0$) and a $34\text{ Hz}$ PLL bandwidth, M1 is identified as the sole instability risk. Fig.~\ref{fig:PLL34_Q0_subsync_increasing} shows the critical active power distributions of the wind farm.
Notably, units at the end of the feeders exhibit higher active power output, demonstrating that power increments from electrically distant units are more prone to triggering this SSO.

Reducing the PLL bandwidth to $11$ Hz suppresses this M1 SSO. But it introduces another instability risk of M5: a real eigenvalue becomes positive. As depicted in Fig.~\ref{fig:PLL11_Q0_static}, the critical active power distribution for this risk exhibits a uniform dispatch across all units.

%
Based on the scenario in Fig.~\ref{fig:PLL34_Q0_subsync_increasing}, having all the units further provide reactive power support ($Q_{s,j} = Q_{g,j} = 0.05\text{ p.u.}$) can bring in both M1 SSO and M2 HFO risks. 
As illustrated in Fig.~\ref{fig:PLL34_Q005_subsync_increasing}, this reactive power output significantly reduces the active power margin for the M1 SSO. Concurrently, Fig.~\ref{fig:PLL34_Q005_high_frequency} reveals the critical dispatch pattern for M2, which exhibits uneven active power outputs in different feeders.

\subsection{Computational Efficiency and Scalability}

\begin{figure}[!tb]
\centering

\includegraphics[width=0.8\linewidth]
    {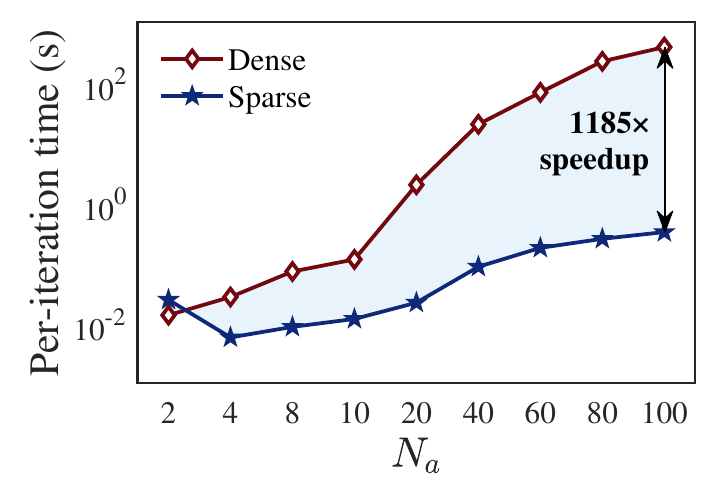}%

\caption{Per-iteration time versus wind-farm size.}
\label{fig:Per-iteration time}
\end{figure}

Practical wind farms typically consist of tens to hundreds of units, leading to rapidly expanding optimization dimensions. To tackle this challenge, Algorithm \ref{alg:SATC} is proposed based on the inherent sparse structure of the problem. By preserving this structured sparsity, the proposed method achieves computational efficiency and scalability for large-scale applications. 
In particular, full-parameter space risk assessments are performed on wind farms ranging from 2 to 100 DFIGs. Their problem sizes, iterations, and average times are reported in Table~\ref{tab:Computational performance at different wind-farm sizes}. 
As shown in Fig.~\ref{fig:Per-iteration time}, the sparse implementation keeps the per-iteration time on the order of seconds even for 100 units, achieving a 1,185-fold computational speedup over the dense approach. It enables the proposed method to solve the 100-unit problem in around 4 minutes. 

\begin{table}[!htbp]
    \centering
    \caption{Computational performance at different wind-farm sizes}
    \label{tab:Computational performance at different wind-farm sizes}
    \setlength{\tabcolsep}{1pt}
    \begin{tabular}{cccc}
        \hline
        \shortstack{Wind-Farm\\Size $N_a$} &
        \shortstack{Decision-Variable\\Dimension} &
        \shortstack{Average\\Iterations} &
        \shortstack{Average\\Time (s)} \\
        \hline
        2 ($\eta=[2]$)               & 169  & 716 & 4   \\
        4 ($\eta=[2,2]$)             & 321  & 569 & 3   \\
        8 ($\eta=[4,4]$)             & 593  & 598 & 5   \\
        10 ($\eta=[5,5]$)            & 729  & 678 & 6   \\
        20 ($\eta=[5,5,5,5]$)        & 1441 & 452 & 7   \\
        40 ($\eta=[10,10,10,10]$)    & 2801 & 549 & 49  \\
        60 ($\eta=[15,15,15,15]$)    & 4161 & 722 & 107 \\
        80 ($\eta=[20,20,20,20]$)    & 5521 & 894 & 204 \\
        100 ($\eta=[25,25,25,25]$)   & 6881 & 710 & 249 \\
        \hline
    \end{tabular}
\end{table}

\section{Conclusions}
\label{sec:Conclusions}
This paper established an optimization-based framework to quantify global small-signal instability risks in  wind farms under granular models. 

Applied to a 20-unit wind farm through full-parameter, control-tuning, and operating-condition analyses, the framework identifies various  intra- and inter-feeder interaction risks.
For intra-feeder risks, unit participation varies across locations even under identical parameters. 
For inter-feeder risks, control tuning exhibits cross-feeder effects on stability regions, where coordinated control adjustments can increase instability risks and aggravate impacts on the receiving-end system.
Moreover, changing operating conditions affect each instability risk differently.
In addition, under weak-grid conditions, active power output variations can induce SSO, HFO, and real-eigenvalue instabilities.
Collectively, these findings provide a global understanding of oscillatory risks in wind farms, guiding planning-stage parameter tuning and operational power dispatch.

Future work will extend this framework to global instability risk mitigation via control tuning and operational dispatch.

\raggedbottom
\appendix[]

\begin{table}[H]
\centering
\caption{DFIG and Cable Parameters}
\label{tab:dfig_cable_parameters}
\footnotesize
\setlength{\tabcolsep}{1.5pt}
\begin{tabular}{c c c c c c}
\hline
Parameter & Value & Parameter & Value & Parameter & Value \\
\hline
$H$ & 4.5 s
& $R_s$ & 0.0109 p.u.
& $R_r$ & 0.0152 p.u. \\

$L_m$ & 10.502 p.u.
& $L_s$ & 10.867 p.u.
& $L_r$ & 10.899 p.u. \\

Cable $R$ & 0.2 $\Omega$/km
& Cable $L$ & 0.6 mH/km
& Cable length $l$ & 2 km \\
\hline
\end{tabular}
\end{table}

\begin{table}[H]
\centering
\caption{Control and Operating Parameters}
\label{tab:control_operating_parameters}
\footnotesize
\setlength{\tabcolsep}{1.5pt}
\begin{tabular}{c c c c c c}
\hline
\multicolumn{6}{c}{Control Parameters} \\
\hline
Parameter & \shortstack{Feasible\\Domain} 
& \shortstack{Baseline\\Value}
& Parameter & \shortstack{Feasible\\Domain} 
& \shortstack{Baseline\\Value} \\
\hline
$K_{p1}$ & $(8.1,40.6)$ & 10
& $K_{i1}$ & $(3.6,90.2)$ & 30 \\

$K_{p2}$ & $(1.5,7.5)$ & 2
& $K_{i2}$ & $(9.6,47.8)$ & 35 \\

$K_{p3}$ & $(0.1,1.7)$ & 0.4
& $K_{i3}$ & $(7.1,281.6)$ & 20 \\

$K_{p4}$ & $(1.5,7.5)$ & 1.6
& $K_{i4}$ & $(9.6,47.8)$ & 20 \\

$K_{p5}$ & $(0.05,1.8)$ & 0.2
& $K_{i5}$ & $(0.2,285.6)$ & 20 \\

$K_{p6}$ & $(1.9,10.6)$ & 2
& $K_{i6}$ & $(4.5,25.1)$ & 20 \\

$K_{p7}$ & $(1.9,10.5)$ & 2
& $K_{i7}$ & $(4.5,24.9)$ & 20 \\

$K_{p8}$ & $(12.5,374.1)$ & 20
& $K_{i8}$ & $(156.7,35255)$ & 2000 \\
\hline

\multicolumn{6}{c}{Operating Parameters} \\
\hline
Parameter & \shortstack{Feasible\\Domain}
& Parameter & \shortstack{Feasible\\Domain}
& Parameter & \shortstack{Feasible\\Domain} \\
\hline
$P_m$ & $(0.1,1.0)$
& $Q_{s\mathrm{ref}}$ & $(-0.2,0.2)$
& $Q_{g\mathrm{ref}}$ & $(-0.2,0.2)$ \\

$\omega_{m\mathrm{ref}}$ & $(0.7,1.2)$
& $U_{dc\mathrm{ref}}$ & $(2.0,8.0)$
& & \\
\hline
\end{tabular}
\end{table}

\bibliographystyle{IEEEtran} \bibliography{Reference}

\newpage

\vfill

\end{document}